\documentclass[pdflatex,sn-mathphys-num]{sn-jnl}

\usepackage{graphicx}%
\usepackage{tikz}%
\usetikzlibrary{calc,positioning}
\usepackage{multirow}%
\usepackage{amsmath,amssymb,amsfonts}%
\usepackage{amsthm}%
\usepackage{mathrsfs}%
\usepackage[title]{appendix}%
\usepackage{xcolor}%
\usepackage{textcomp}%
\usepackage{manyfoot}%
\usepackage{booktabs}%
\usepackage{algorithm}%
\usepackage{algorithmicx}%
\usepackage{algpseudocode}%
\usepackage{listings}%

\usepackage{url}
\providecommand{\burl}[1]{\url{#1}}
\usepackage{xspace}
\usepackage{caption}
\usepackage{longtable}
\usepackage{cleveref} 
\usepackage{utfsym, xcolor} 
\usepackage{float}
\usepackage{multirow}
\usepackage{csquotes}
\usepackage{array}%

\newcommand{\ie}{\textit{i.e.},\xspace}
\newcommand{\adhoc}{\textit{ad-hoc}\xspace}
\newcommand{\apriori}{\textit{a priori}\xspace}
\newcommand{\aposteriori}{\textit{a-posteriori}\xspace}

\begin{document}

\title{Toward scalable and coherent statistical inference of evolutionary history with indels}


\author*[1,2,3]{\fnm{Mattes} \sur{Mrzik}}\email{mrzi@zhaw.ch}

\author[1,3]{\fnm{Manuel} \sur{Gil}}\email{giln@zhaw.ch}
\equalcont{Shared senior author.}

\author[1,3]{\fnm{Maria} \sur{Anisimova}}\email{anis@zhaw.ch}
\equalcont{Shared senior author.}

\affil*[1]{\orgdiv{Institute of Computational Life Sciences}, \orgname{Zürich University of Applied Sciences}, \orgaddress{ \city{Wädenswil}, \postcode{8820}, \country{Switzerland}}}

\affil[2]{\orgdiv{Faculty of Science}, \orgname{University of Zürich}, \orgaddress{\city{Zürich}, \postcode{8057}, \country{Switzerland}}}

\affil[3]{\orgname{Swiss Institute of Bioinformatics}, \orgaddress{ \city{Lausanne}, \postcode{1015}, \country{Switzerland}}}

\abstract{Alignment and phylogenetic tree inference are fundamentally interconnected, as both seek to reconstruct complementary aspects of the same underlying evolutionary history.
However, when treated as separate tasks, they often rely on different modeling assumptions, leading to model misspecification and  inconsistencies.
To limit this and to ensure coherent use of a single evolutionary model in multi-step pipelines or joint inference approaches, explicit insertion and deletion (indel) models are required.
These provide a mechanistic representation of the homology paths induced by indels, thereby linking sequence alignment and phylogenetic trees within a unified evolutionary framework.
From a biological perspective, indel modeling is further motivated by the fact that indels are a major source of genomic variation and carry historical signal.
Despite this, they remain poorly handled in most phylogenetic pipelines, particularly with respect to modeling of multiple-site (long) indels, due to their modeling complexity and the associated computational cost.
As sequence datasets grow ever larger, scalability is a prerequisite for analyzing them in full, since methods that cannot handle hundreds or thousands of sequences force researchers to discard data or restrict their analyses.
Moreover, uncertainty in estimates, particularly in multi-step pipelines, is often ignored, resulting in biased inference and underestimated variance, thereby motivating inference approaches that account for this uncertainty rather than treating estimates as fixed truth.
To date, no existing method successfully combines scalability, explicit indel modeling, coherent use of a single evolutionary model, and principled treatment of uncertainty.
This chapter examines the current state of indel modeling with respect to these outlined challenges and practical considerations.
This should help readers choose an appropriate existing solution or inform their future research.}




\maketitle

\section{Introduction}


Multiple sequence alignment (MSA) and phylogenetic trees are closely related concepts when it comes to representing the evolutionary history of sequences. 
MSAs are hypotheses about character homology, expressed by placing characters presumed to share a common ancestry at the same alignment position.
Sometimes MSAs are also used to represent structural or functional concordance \cite{westessonAccurateReconstructionInsertionDeletion2012,iantornoWhoWatchesWatchmen2014}, but in phylogenetics the focus is usually on evolutionary homology.
MSAs provide no information about past events of the evolutionary processes that shaped the observed sequences.
To address this, we must consider the phylogenetic tree. 
It provides the pattern of bifurcations relating the observed sequences, corresponding to speciation or gene duplication events, while branch lengths represent a model-dependent measure of evolutionary change.
Similarly, the phylogenetic tree represents only the evolutionary history of full sequences, but not their individual characters.
Still, even in conjunction, the tree and MSA do not fully describe the evolutionary history of sequences.
Rather, a multitude of substitution and indel (insertion and deletion) scenarios could correspond to the observed sequences and their representations via the MSA.
This chapter focuses on these small-scale mutations, excluding events such as recombination, inversion, or horizontal transfer.
Ancestral sequence reconstruction (ASR) \cite{pupkoFastAlgorithmJoint2000} aims to fill this gap by assigning to each internal node of the phylogenetic tree a snapshot of the sequence at this point in time.
When ancestral sequences are included in the MSA, alignment columns no longer merely represent sets of homologous characters.
Instead, gaps specify indel events along the phylogenetic tree, thereby defining the homology paths of individual characters, which are also referred to as indel histories \cite{fleissnerSimultaneousStatisticalMultiple2005, redelingsIncorporatingIndelInformation2007, kimIndelignProbabilisticFramework2007}.
Consequently, indels should play an integral role in evolutionary models that are used in inference methods, as they provide the link between the MSA and the phylogenetic tree, enabling a coherent representation of the underlying evolutionary process.
\par
Besides their importance for coherent modeling, indels are biologically relevant, as they constitute a major source of genomic variation \cite{redelingsInsertionsDeletionsComputational2024} and have been associated with disease-related gene defects \cite{chuzhanovaMetaanalysisIndelsCausing2003} and functional changes in proteins \cite{linEffectsShortIndels2017, topolskaDeepIndelMutagenesis2025, yangInsertionDeletionEvents2024}.
Consequently, capturing the evolutionary information they carry is essential, as this information is either lost when gaps are ignored or distorted when they are interpreted without an explicit indel model.
Despite this interdependence, ASR, MSA, and tree inference are often treated as separate tasks, a practice driven by computational and modeling constraints, historical convention, or a narrower focus on only one of the three problems.
Not taking this connection into account means that one is treated as fixed input data when inferring the other.
This ignores the uncertainty in the input data, which can lead to incorrect or biased results \cite{mdmukarramhossainEvidenceStatisticalInconsistency2015}.


\par
This motivates the first distinction in \autoref{fig:multi-step}: whether uncertainty in upstream estimates is propagated or ignored.
The second distinction concerns model coherence, that is, whether the different inference tasks share a common evolutionary model.
In practice, phylogenetic analyses are often conducted using specialized tools for individual tasks with methods often selected on the basis of widespread adoption rather than their compatibility with the remainder of the inference pipeline \cite{jermiinNewPhylogeneticProtocol2020}.
While pragmatic, this mixed approach typically combines methods based on different models or score-based objective functions, inevitably leading to model misspecification across the inference pipeline.
As discussed in the context of homology paths, gaps in an MSA reflect historical indel events.
Consequently, explicit modeling of indels is natural and necessary for linking alignments and phylogenetic trees, and is therefore a necessity for coherent statistical inference.
\par
Another useful distinction among inference pipelines is whether the individual inference tasks are performed in separate steps or jointly.
In multi-step approaches, the tasks are clearly separated: for example, an MSA is first inferred and then used as input for tree estimation \cite{gilMethodologiesPhylogeneticInference2015, jermiinNewPhylogeneticProtocol2020}.
This can be packaged into a single tool, as in SATé \cite{liuRapidAccurateLargeScale2009}, or set up manually by calling an alignment tool followed by a tree inference tool.
Such \enquote{two-phase} approaches need not be limited to a single pass.
Instead, alignment and tree estimation can also be alternated, with each newly inferred tree guiding the construction of an updated alignment, and each updated alignment serving as the basis for a new tree estimate \cite{liuRapidAccurateLargeScale2009, liuSATeIIVeryFast2012}.
Joint approaches, by contrast, infer the alignment and the tree simultaneously rather than in separate steps.
Bayesian approaches \cite{fleissnerSimultaneousStatisticalMultiple2005, novakStatAlignExtendableSoftware2008, redelingsIncorporatingIndelInformation2007, westessonHandAlignBayesianMultiple2012} explore the space of trees and alignments simultaneously, using stochastic search or sampling.
Frequentist approaches such as POY (with direct optimization) \cite{wheelerPOYVersion52015} and the JATI concept \cite{pecerskaJointAlignmentTree2021} instead alternate tree rearrangements with modifications of sub-alignments.

\par
The rapid growth in the number of sequenced genomes \cite{koepfliGenome10KProject2015,lewinEarthBioGenomeProject2018} has created a demand for scalable phylogenetic inference methods \cite{nagyNovelPhylogeneticMethods2020}.
As sequencing costs continue to decline and high-throughput sequencing becomes increasingly accessible \cite{mardisDNASequencingTechnologies2017}, researchers work with datasets containing tens of thousands of sequences \cite{koepfliGenome10KProject2015,elbeDataDiseaseDiplomacy2017, lewinEarthBioGenomeProject2018, zhouEnteroBaseUsersGuide2020}.
This rapid expansion of available genomic data far outpaces the development of computational methods capable of analyzing such large datasets while maintaining biological realism, especially when it comes to indels.
The resulting discrepancy between data availability and analytical capability has forced researchers to compromise between model realism and computational feasibility. 
Downsampling datasets to manageable sizes reduces the computational burden but sacrifices the substantial inferential power offered by larger datasets \cite{dewittUsingGenotypeAbundance2018,fengDenseSamplingBird2020,deabreu-jrMuseomicsTreeSquirrels2020}.
On the other hand, simplified models neglect important evolutionary processes such as indels, and even in cases where indels are the primary interest of a study \cite{yangInsertionDeletionEvents2024} or are frequent in the dataset \cite{rileyDifficultyAligningIntrinsically2023}, researchers working with large datasets resort to methods without explicit indel modeling.

\begin{figure}[H]
\centering
\newcommand{\examplebox}[3][e.g.]{%
  \tikz[baseline=-0.5ex]{%
    \node[
      draw,
      rounded corners=2pt,
      fill=blue!20,
      align=center,
      text width=#2,
      inner sep=3pt
    ] {#1\ #3};%
  }%
}

\newcommand{\warningbox}[2]{%
  \tikz[baseline=-0.5ex]{%
    \node[
      draw,
      rounded corners=2pt,
      fill=red!30,
      align=center,
      text width=#1,
      inner sep=3pt
    ] {#2};%
  }%
}

\newcommand{\figcite}[1]{\textsuperscript{\scriptsize\cite{#1}}}

\newlength{\AExampleWidth}
\newlength{\wLabel}
\newlength{\wA}
\newlength{\wB}
\newlength{\wC}
\newlength{\hHead}
\newlength{\hRowOne}
\newlength{\hRowTwo}
\newlength{\cellPadX}
\newlength{\topPad}
\newlength{\boxGap}
\newlength{\lineWidth}
\newlength{\wLabelText}
\newlength{\wAText}
\newlength{\wBText}
\newlength{\wCText}
\newlength{\wBCText}
\newlength{\wABox}
\newlength{\wBBox}
\newlength{\wCBox}
\newlength{\wBCBox}

\begin{tikzpicture}
  \setlength{\wLabel}{2.4cm}
  \setlength{\wA}{3.8cm}
  \setlength{\wB}{4.5cm}
  \setlength{\wC}{4.3cm}

  \setlength{\hHead}{0.6cm}
  \setlength{\hRowOne}{2.6cm}
  \setlength{\hRowTwo}{4.4cm}

  \setlength{\cellPadX}{10pt}
  \setlength{\topPad}{0.35cm}
  \setlength{\boxGap}{0.15cm}
  \setlength{\lineWidth}{0.4pt}

  \setlength{\wLabelText}{\dimexpr\wLabel-2\cellPadX\relax}
  \setlength{\wAText}{\dimexpr\wA-2\cellPadX\relax}
  \setlength{\wBText}{\dimexpr\wB-2\cellPadX\relax}
  \setlength{\wCText}{\dimexpr\wC-2\cellPadX\relax}
  \setlength{\wBCText}{\dimexpr\wB+\wC-2\cellPadX\relax}

  \setlength{\wABox}{\dimexpr\wAText-0.2cm\relax}
  \setlength{\wBBox}{\dimexpr\wBText-0.2cm\relax}
  \setlength{\wCBox}{\dimexpr\wCText-0.2cm\relax}
  \setlength{\wBCBox}{\dimexpr\wBCText-0.4cm\relax}

  \coordinate (x0) at (0,0);
  \coordinate (x1) at ($(x0)+(\wLabel,0)$);
  \coordinate (x2) at ($(x1)+(\wA,0)$);
  \coordinate (x3) at ($(x2)+(\wB,0)$);
  \coordinate (x4) at ($(x3)+(\wC,0)$);

  \coordinate (y0) at (0,0);
  \coordinate (y1) at ($(y0)+(0,-\hHead)$);
  \coordinate (y2) at ($(y1)+(0,-\hRowOne)$);
  \coordinate (y3) at ($(y2)+(0,-\hRowTwo)$);

  \coordinate (rowNoCenter) at ($(y1)!0.5!(y2)$);
  \coordinate (rowWithCenter) at ($(y2)!0.5!(y3)$);

  \draw[line width=\lineWidth] (x0 |- y1) -- (x4 |- y1);
  \draw[line width=\lineWidth] (x0 |- y2) -- (x4 |- y2);

  \draw[line width=\lineWidth] (x1 |- y0) -- (x1 |- y3);
  \draw[line width=\lineWidth] (x2 |- y0) -- (x2 |- y3);
  \draw[line width=\lineWidth] (x3 |- y2) -- (x3 |- y3);

  \coordinate (cellA-nw) at (x1 |- y1);
  \coordinate (cellA-ne) at (x2 |- y1);
  \coordinate (cellA-sw) at (x1 |- y2);
  \coordinate (cellA-se) at (x2 |- y2);
  \coordinate (cellB-nw) at (x2 |- y1);
  \coordinate (cellB-ne) at (x4 |- y1);
  \coordinate (cellB-sw) at (x2 |- y2);
  \coordinate (cellC-nw) at (x1 |- y2);
  \coordinate (cellC-ne) at (x2 |- y2);
  \coordinate (cellC-sw) at (x1 |- y3);
  \coordinate (cellD-nw) at (x2 |- y2);
  \coordinate (cellD-ne) at (x3 |- y2);
  \coordinate (cellD-sw) at (x2 |- y3);
  \coordinate (cellE-nw) at (x3 |- y2);
  \coordinate (cellE-ne) at (x4 |- y2);
  \coordinate (cellE-sw) at (x3 |- y3);

  \setlength{\AExampleWidth}{\wA}
  \addtolength{\AExampleWidth}{-2\cellPadX}

  \node[align=center, yshift=-0.3cm] at ($(x1)!0.5!(x2)$) {\textbf{in-coherent}};
  \node[align=center, yshift=-0.3cm] at ($(x2)!0.5!(x4)$) {\textbf{coherent}};

  \node[anchor=east, align=right] at ($(x1 |- rowNoCenter)+(-0.12cm,0)$)
    {\textbf{no}\\\textbf{uncertainty}};

  \node[anchor=north, align=center] at ($(cellA-nw)!0.5!(cellA-ne)$)
    {A) \textit{multi-step}};

  \node[
    draw,
    rounded corners=2pt,
    fill=blue!20,
    align=center,
    text width=\AExampleWidth,
    inner sep=3pt,
    outer sep=0pt
  ] at ($(cellA-sw)!0.5!(cellA-ne)$) {e.g. MAFFT\figcite{katohMAFFTNovelMethod2002} $\rightleftarrows$ IQ-TREE\figcite{wongIQTREE3Phylogenomic2026};\\SATé\figcite{liuSATeIIVeryFast2012}};

  \node[anchor=north, align=center] at ($(cellB-nw)!0.5!(cellB-ne)$)
    {B) \textit{multi-step or joint frequentist}};
  \node[anchor=center, align=left, text width=\wBCText, inner sep=0pt, outer sep=0pt]
    at ($(cellB-sw)!0.5!(cellB-ne)$)
    {\examplebox[the only representative:]{\wBCBox}{JATI\figcite{pecerskaJointAlignmentTree2021}}};

  \node[anchor=east, align=right] at ($(x1 |- rowWithCenter)+(-0.12cm,0)$)
    {\textbf{with}\\\textbf{uncertainty}};

  \node[anchor=north, align=center] at ($(cellC-nw)!0.5!(cellC-ne)$)
    {C) \textit{multi-step}};
  \node[anchor=center, align=left, text width=\wAText, inner sep=0pt, outer sep=0pt]
    at ($(cellC-sw)!0.5!(cellC-ne)$)
    {%
      \examplebox{\wABox}{%
        GUIDANCE2\figcite{selaGUIDANCE2AccurateDetection2015} $\rightarrow$ RAxML -a\figcite{kozlovRAxMLNGFastScalable2019};\\
        T-Coffee\figcite{notredameTCoffeeNovelMethod2000} $\rightarrow$ wpSBOOT\figcite{changIncorporatingAlignmentUncertainty2021}%
      } \\[\boxGap]
      \warningbox{\wABox}{approximate uncertainty}
    };

  \node[anchor=north, align=center] at ($(cellD-nw)!0.5!(cellD-ne)$)
    {D) \textit{full joint Bayesian}};
  \node[anchor=center, align=left, text width=\wBText, inner sep=0pt, outer sep=0pt]
    at ($(cellD-sw)!0.5!(cellD-ne)$)
    {%
      \examplebox{\wBBox}{BAli-Phy\figcite{redelingsBAliPhyVersion32021};\\HandAlign\figcite{westessonHandAlignBayesianMultiple2012};\\ StatAlign\figcite{novakStatAlignExtendableSoftware2008}} \\[\boxGap]
      \warningbox{\wBBox}{does not scale}
    };

  \node[anchor=north, align=center] at ($(cellE-nw)!0.5!(cellE-ne)$)
    {E) \textit{multi-step or}\\\textit{joint frequentist}};
  \node[anchor=center, align=left, text width=\wCText, inner sep=0pt, outer sep=0pt]
    at ($(cellE-sw)!0.5!(cellE-ne)$)
    {%
      \warningbox{\wCBox}{no tool available} \\[\boxGap]
      \warningbox{\wCBox}{approximate uncertainty}
    };
\end{tikzpicture}
\caption{Tools can be categorized by whether they use a coherent model that includes indels and how they treat uncertainty; examples are shown in blue and drawbacks in red. \textbf{A)} Multi-step approaches based on specialized tools can be scalable \cite{liuSATeIIVeryFast2012}, however, different models are often used for individual tasks, leading to model misspecification. Furthermore, uncertainty in intermediate estimates is often not propagated through the pipeline: either the upstream tool does not quantify uncertainty or, when it does, downstream tools do not incorporate it into their inference.
\textbf{B)} One way to improve upon these pipelines is to make them coherent, \ie\ to use the same evolutionary model for both sequence alignment and phylogenetic inference. For this, indel models capable of representing homology paths become a necessity. Such approaches can remain highly scalable and offer a good compromise between the widely used incoherent pipelines (A) and the statistically rigorous but computationally expensive full joint Bayesian approaches (D).
\textbf{C)} Another direction for improving upon the approaches in A) is to account for the uncertainty in the estimates passed from one step to the next, as treating these intermediates as fixed truth leads to an underestimation of variance and overconfidence in potentially incorrect estimates. For multi-step approaches, uncertainty propagation is only possible in an approximate manner.
\textbf{D)} Bayesian joint methods combine two desirable properties: a coherent framework for the joint inference of alignments and phylogenies and uncertainty quantification through posterior distributions. However, their computational cost increases so rapidly with the number of sequences that analyses of large datasets become infeasible.
\textbf{E)} An important open challenge is the development of coherent multi-step or joint methods in the frequentist framework that both quantify uncertainty in intermediate estimates and propagate it during subsequent refinement steps.
}
\label{fig:multi-step}
\end{figure}


\par
This underscores the need for scalable methods capable of accurately modeling indels without sacrificing computational efficiency.
Crucially, such methods should rest on a statistical foundation: explicit models of sequence evolution bring key advantages over \adhoc score-based approaches, providing a coherent probabilistic framework for quantifying uncertainty, enabling model comparison and selection, offering interpretability, and allowing joint inference of trees, alignments, and ancestral states rather than treating them as separate problems.
However, as we discuss below, no current method fully achieves this, and existing approaches inevitably trade off biological realism against computational efficiency.

\section{Circular Dependency between Alignment and Phylogenetic Tree}
\label{sec:circular_dependency}


Many tree inference tools take an MSA as input and use character homology to infer the evolutionary relationships between the sequences \cite{katohMAFFTNovelMethod2002, mirarabPASTAUltraLargeMultiple2014, boguszPhylogeneticTreeEstimation2017}.
Even though every column carries limited information about the phylogenetic tree along which the sequences evolved, inference becomes possible when the information is aggregated over the whole length of the alignment. 
Similarly, many alignment tools rely on an input (guide) tree \cite{russellMultipleSequenceAlignment2014}, because an estimate of the phylogenetic relationships between homologous sequences can facilitate finding the homologies at the character level.
ASR methods typically require both an MSA and a phylogenetic tree as input.
The MSA provides information about the homologous positions across the sequences and their character states, while the tree provides the evolutionary relationships between the sequences and defines the lineages along which ancestral states are inferred.

\par
Neglecting the dependency between these tasks can lead to systematic biases and incorrect inferences.
Tools that assume one to be a fixed input when inferring the other ignore that what they treat as data is itself an estimate of an unknown truth, produced by some other method.
Problems arise through three different mechanisms.
First, bias and errors in the input \enquote{data} are propagated and not corrected even if we find evidence against them.
Second, treating input as fixed data does not account for the uncertainty present in that estimate, leading to an underestimation of variance.
Third, the input may have been estimated under a different evolutionary model than the one assumed by the current tool, leading to statistical inconsistencies.
We examine these now in more detail.

\subsection{Bias and Error Propagation}
\label{sec:bias_and_error}


As mentioned, many alignment tools take a tree as input, or infer one using quick methods as the first step \cite{katohMAFFTNovelMethod2002, mirarabPASTAUltraLargeMultiple2014}.
These guide trees are often inferred using pairwise distance methods, relying either on pairwise alignments or alignment-free approaches \cite{boguszPhylogeneticTreeEstimation2017, russellMultipleSequenceAlignment2014}, although they can also be generated by more sophisticated, character-based methods that require an MSA \cite{liuRapidAccurateLargeScale2009, russellMultipleSequenceAlignment2014}.
This perfectly illustrates the circular dependency.
Each of these approaches may lead to a guide tree that is incorrect, which leads to systematic errors during alignment inference \cite{sieversSystematicExplorationGuidetree2014, tanSimpleChainedGuide2015}.

\par
Conversely, the choice of an alignment tool also affects tree inference.
Liu \textit{et al.} \cite{liuRapidAccurateLargeScale2009} and Wong \textit{et al.} \cite{wongAlignmentUncertaintyGenomic2008} showed that using alternative alignment tools to construct the input MSA for tree inference can yield substantially divergent trees, as well as differing conclusions about evolutionary mechanisms.
One reason for this variability is that most alignment tools rely on heuristics.
This is because finding an optimal MSA is NP-hard, even under simple scoring functions \cite{wangComplexityMultipleSequence1994}.
Thus, the accuracy of the tree inferred from an MSA depends on the accuracy of this MSA.
Since alignment tools may place gaps inaccurately, the resulting indel estimates can reflect alignment heuristics rather than evolutionary relationships and indel dynamics, introducing systematic biases \cite{ashkenazyIndelReliabilityIndelBased2014}.
For example, errors in the MSA can exacerbate long branch attraction and, worse still, such incorrect topologies may be assigned high statistical support, giving false confidence in a wrong result \cite{mdmukarramhossainEvidenceStatisticalInconsistency2015}.

\par
Circular dependency also arises when estimating indel rates and length distributions.
Many alignment tools implicitly encode indel parameters via gap-opening and gap-extension penalties, which serve as proxies for the unknown indel rate and indel length distribution \cite{redelingsInsertionsDeletionsComputational2024}.
However, these penalties must be chosen \apriori even though they are a proxy for parameters that are themselves of interest.
Since there is no rigorous methodology for estimating these penalties directly from unaligned sequences \cite{levykarinInferringRatesLengthDistributions2017}, misspecification can bias the inferred alignment and, consequently, inference of indel rates and length distributions \cite{liuBarkingWrongTreelength2009}.

\par
ASR strongly depends on both the input MSA and the phylogeny \cite{seppeyImpactPhylogeneticMethod2025}.
However, no circular dependency arises here, as during tree inference the ancestral states are typically integrated out \cite{guindonNewAlgorithmsMethods2010, kozlovRAxMLNGFastScalable2019, wongIQTREE3Phylogenomic2026}.

\par
Beyond the impacts discussed above, downstream effects of alignment errors have been studied in the context of positive selection \cite{fletcherEffectInsertionsDeletions2010, markova-rainaHighSensitivityAligner2011}, molecular adaptation \cite{blackburneClassMultipleSequence2013}, and functional inference \cite{miklosHowReliablyCan2008}.
Quantifying the bias in input \enquote{data} and how it propagates is difficult because its impact depends on the sequence alphabet, taxon sampling, number of sequences, divergence levels, and the sensitivity of the downstream method \cite{mdmukarramhossainEvidenceStatisticalInconsistency2015}.
Potentially, joint MSA-tree or MSA-tree-ASR inference methods could help to avoid such biases, although the statistical properties of joint methods are still a matter of future research.

\subsection{Ignoring Uncertainty}
\label{sec:uncertainty}
Treating input as fixed \enquote{truth} ignores the uncertainty present in that estimate, leading to an underestimation of variance and overconfidence in possibly wrong estimates \cite{lunterBayesianCoestimationPhylogeny2005, mdmukarramhossainEvidenceStatisticalInconsistency2015}, as near or equally optimal solutions representing biologically plausible alternatives are ignored and not passed downstream \cite{redelingsInsertionsDeletionsComputational2024}.
For example, different alignments with similar score may place gaps differently, making downstream inferences sensitive to this unreliable gap placement \cite{redelingsInsertionsDeletionsComputational2024}. 
As Bayesian methods provide an estimate of the posterior distribution they naturally incorporate uncertainty in their estimates.
Though, out of convenience downstream methods may still only use a point estimate from the posterior distribution \cite{gilMethodologiesPhylogeneticInference2015}.
However, because in phylogenetics there are far too many plausible samples contributing significantly to the likelihood, selecting the maximum \aposteriori is unstable and instead a maximum posterior decoding should be constructed \cite{durbinBiologicalSequenceAnalysis1998}.
But the issue of only using a point estimate remains in this case, too.

\par
For frequentist and score-based methods where no distribution over estimates is provided, the uncertainty of inferred results can be estimated through a range of approaches that have been proposed and discussed \cite{yangBranchLengthPriorInfluences2005}, such as bootstrapping \cite{hillisEmpiricalTestBootstrapping1993}, jackknife \cite{desalleTechniquesMolecularSystematics2002}, confidence sets with stochastic backtracking \cite{maioloProPIPToolProgressive2021}, and approximate LRT (aLRT) \cite{anisimovaSurveyBranchSupport2011} or other approximations \cite{lemoineRenewingFelsensteinsPhylogenetic2018}.
Similar to how downstream analyses of Bayesian results sometimes discard the full posterior and retain only a point estimate, downstream methods may equally fail to incorporate available uncertainty measures even when they are provided for frequentist or score-based estimates.
Therefore, it is crucial to pay attention to uncertainty estimation and propagation to avoid overconfidence in potentially incorrect inferences.
Unlike Bayesian approaches, frequentist methods incorporate uncertainty only approximately by passing uncertainty measures from one inference stage to the next.
For example, alignment uncertainty may be accounted for by down-weighting low-confidence columns during tree inference \cite{kozlovRAxMLNGFastScalable2019}, or averaging over a collection of alternative alignments \cite{ashkenazyMultipleSequenceAlignment2019, edgarMuscle5HighaccuracyAlignment2022, changIncorporatingAlignmentUncertainty2021}.

\subsection{Model Misspecification and Inconsistencies}
\label{sec:model_misspecification}

Different stages of typical phylogenetic pipelines often use different models \cite{gilMethodologiesPhylogeneticInference2015, liuSATeIIVeryFast2012}.
For example, alignments are commonly inferred using heuristics that rely on scoring functions rather than statistical modeling, or do not model among-site rate variation \cite{russellMultipleSequenceAlignment2014}, while downstream tree inference and ASR typically employ substitution models with rate variation to achieve better biological realism and higher accuracy \cite{yangAmongsiteRateVariation1996, yangMolecularEvolutionStatistical2014}.
Applying inconsistent modeling assumptions across steps makes the pipeline incoherent and, in alternating approaches, leaves convergence unclear.
Additionally, the model used in each step can be misspecified when the true evolutionary process violates the assumptions it makes.
Common assumptions are stationarity, reversibility, and homogeneity of the Markov process, that rates do not vary over time, and that sites are independent and identically distributed \cite{arenasTrendsSubstitutionModels2015, jermiinNewPhylogeneticProtocol2020}, and violating them can lead to incorrect estimates \cite{hoTracingDecayHistorical2004, jermiinBiasingEffectCompositional2004}.
To limit misspecification, Jermiin \textit{et al.} \cite{jermiinNewPhylogeneticProtocol2020} proposed a new phylogenetic protocol in which the assumptions of the approach are assessed against the data.
This choice must balance under- and over-parameterization, and it is vulnerable to confirmation bias.
Moreover, the best model among a set of candidates may still be inadequate, which is why inference should be followed by a goodness-of-fit test \cite{goldmanStatisticalTestsModels1993, bollbackBayesianModelAdequacy2002}.
If the fit is poor, the choice of model should be revised and the inference repeated.
In contrast to two-step approaches, where fit is assessed treating the alignment as data, joint inference would require assessing it with respect to the unaligned sequences.
In iterative joint approaches, goodness-of-fit could alternatively be assessed periodically on the current alignment.
How to do this properly remains to be investigated.
\par
A trade-off arises between coherence and fit.
Coherence requires one model to serve both alignment and tree inference, which restricts the choice to models applicable to both tasks.
A potentially better-fitting model is therefore given up, even if it is applicable to one of the tasks.
Whether the gain in coherence outweighs the loss in fit remains to be investigated.


\phantom{}\\ 
Although phylogenetic tasks can be considered separately, they are fundamentally interconnected and should be approached as parts of a unified framework for understanding evolutionary relationships.
A joint treatment under a single coherent model is therefore desirable in principle.
Since both tasks depend on the underlying homology relationships among characters, maintaining coherence between those tasks requires explicit modeling of indel events and the homology paths they induce.
Additionally, having a statistical model enables principled uncertainty quantification and hypothesis testing.

\section{Challenges and Opportunities of Indel Modeling}
\label{sec:neglecting_indels}


Besides their importance for coherent modeling, indels are biologically relevant, as they constitute a major source of genomic variation and represent the second most common type of mutation after substitutions \cite{brittenMajorityDivergenceClosely2003,yangInsertionDeletionEvents2024}.
Notably, they are a key contributor to functional protein changes \cite{linEffectsShortIndels2017, topolskaDeepIndelMutagenesis2025, yangInsertionDeletionEvents2024}, have been associated with disease-related gene defects \cite{chuzhanovaMetaanalysisIndelsCausing2003}, and are therefore subject to selection pressure \cite{periniShortINDELsSNPs2025}.
%
%
Both substitutions and indels leave observable traces in sequences, even though events themselves are not observable but have to be inferred by comparative analysis of homologous sequences.
However, unlike substitutions, indel events regularly span multiple sites and alter sequence length \cite{wygodaStatisticalFrameworkDetermine2024}.
Indel events that arise over time can merge and overlap, masking the history of the characters involved.
Consequently, multiple-character indels over time lead to complex site dependencies, making it impossible to reconstruct indel history without considering the entire sequence.
Therefore, they pose significant modeling and computational challenges. 
%
%
As a consequence, many computational methods do not model indels explicitly.
Some ignore them entirely \cite{pupkoFastAlgorithmJoint2000, guindonNewAlgorithmsMethods2010, wongIQTREE3Phylogenomic2026}, treating alignment gaps as missing data.
Others make oversimplified assumptions, for example by treating indels as single-site events \cite{bouchard-coteEvolutionaryInferencePoisson2013, jowkarARPIPAncestralSequence2023}, assuming unobservable fragments \cite{thorneInchingRealityImproved1992}, or relying on \adhoc scoring functions \cite{katohMAFFTNovelMethod2002, notredameTCoffeeNovelMethod2000, mirarabPASTAUltraLargeMultiple2014} instead of explicit evolutionary models.

\subsection{Gap Signal Loss and Placement Bias}
If gaps are placed without considering the distinct evolutionary history of indels, MSAs are often masked or trimmed to remove hard-to-align regions, which are typically gap-rich and labeled as \enquote{unreliable} in an attempt to increase the signal-to-noise ratio \cite{castresanaSelectionConservedBlocks2000, talaveraImprovementPhylogeniesRemoving2007, dressNoisyIdentificationProblematic2008, hartmannUsingESTsPhylogenomics2008, capella-gutierrezTrimAlToolAutomated2009, criscuoloBMGEBlockMapping2010, tumescheitCIAlignHighlyCustomisable2022, steenwykClipKITMultipleSequence2020}.
We focus on the historical signal, which carries information about the tree topology and branch lengths \cite{wrobelStatisticalMeasuresUncertainty2008, dessimozPhylogeneticAssessmentAlignments2010}.
In practice, alignment trimming is often done using \adhoc or manual methods \cite{anisimovaFindingBalanceMathematical2010}.
More systematic filtering approaches have since been developed, but whether filtering removes unreliable regions or discards informative signal and leads to underestimation of variability inevitably depends on the downstream inference tool, filtering method, and the data under consideration.
Nevertheless, indels are known to contain valuable phylogenetic information \cite{dessimozPhylogeneticAssessmentAlignments2010,birthInsertionsDeletionsPhylogenetic2022} that is discarded when gap-rich regions are filtered or when gaps are treated as missing data.
In particular, they can remain informative at deep evolutionary divergences, because indel events saturate slower than substitutions \cite{guptaPhylogenyProteobacteriaRelationships2000, rokasRareGenomicChanges2000,belinkyLargeScaleParsimonyAnalysis2010, kuriharaIndelVariationMitochondrial2025}.
For closely related species, indels can be common and also provide substantial signal \cite{brittenMajorityDivergenceClosely2003, wetterbomComparativeGenomicAnalysis2006}.
Despite the fact that inferred gaps are subject to error, a comparative study of several filtering methods for single-gene phylogenetic inference found that trees inferred from filtered MSAs were, on average, less accurate than those inferred from unfiltered MSAs \cite{tanCurrentMethodsAutomated2015}.
Rather than investing effort in deciding which, if any, gap-rich regions should be removed, it is preferable to model indels explicitly from the outset, thereby improving the accuracy of inferred indel events and allowing informative gap patterns to contribute reliably to downstream inference.

\par
Gap patterns inferred during sequence alignment are used as evidence in downstream analyses \cite{caspiIdentificationTransposableElements2006, mccrowAlignmentPhylogeneticallyUnambiguous2009, williamsSequenceContextIndel2013}.
Without an explicit indel model, however, both model misspecification and heuristic approximations can introduce systematic biases into the inferred alignment \cite{changEmpiricalAnalysisProtein2004}, potentially distorting the biological conclusions drawn from these gap patterns \cite{hsingIndelPDBDatabase2008, liuBarkingWrongTreelength2009}.  
A common manifestation of this is treating indels not as evolutionary events but as gap artifacts during alignment inference, which can cause both over- and under-alignment.
Over-alignment is a systematic tendency to align nonhomologous residues into the same column, resulting in too few gaps and overly short MSAs \cite{nuteEvaluatingStatisticalMultiple2019}.
This phenomenon arises when traditional progressive aligners over-penalize insertions.
During progressive alignment along the guide tree, insertions and deletions are not distinguished and are treated simply as gaps.
A gap representing a deletion is penalized only once.
In contrast, when the gap represents an insertion, it is penalized repeatedly on every branch from its point of occurrence to the root of the guide tree.
This leads to an overestimation of substitutions and deletions, an underestimation of insertions, and overly short alignments that imply implausible indel histories \cite{loytynojaPhylogenyAwareGapPlacement2008}.
Conversely, under-alignment is the systematic tendency to leave homologous residues unaligned, which results in too many gaps and overly long MSAs \cite{nuteEvaluatingStatisticalMultiple2019}.
Stochastic indel models or tree-aware score-based approaches are mitigating this problem, but only to a limited extent if they still treat indels as single-site events. 
When the nature of indels is the primary focus of inference, as in analyses of indel patterns and rates, it is especially important to employ realistic long-indel models, because single-site indel models treat multi-site gaps as the result of multiple independent single-site events rather than of a single indel event spanning multiple sites.
Consequently, these models tend to infer shorter gaps and overestimate indel rates \cite{maioloProgressiveMultipleSequence2018a}.

\subsection{Violation of Site Independence}
As discussed above, long indel events introduce dependencies between sites.
Moreover, both substitutions and indel events are themselves context dependent \cite{sungAsymmetricContextDependentMutation2015, kvikstadRideWaveletMultiscale2009}.
Consequently, the common assumption of site independence is a convenient simplification even in models that consider substitutions alone.
Nevertheless, some substitution models account for limited forms of dependence.
Codon models introduce structured dependence by grouping sites into triplets, thereby restricting interactions to codon positions \cite{gilCodonPhyMLFastMaximum2013}.
Another approach uses pairwise overlapping dependencies \cite{siepelPhylogeneticEstimationContextDependent2004}.
More expressive models, such as language-model approaches, can capture complex dependencies \cite{lvProLLaMAProteinLarge2026} but it is not easy to integrate them into tree-based mechanistic models.
Incorporating both context-dependency and explicit indel modeling poses a substantial challenge, since the context for mutational events depends on neighboring sites, while indel events continuously change which sites are adjacent.
A coherent framework that combines both components therefore remains an open problem.

\phantom{}\\
These considerations highlight a central trade-off: realism in indel modeling reduces bias and improves signal extraction, whereas tractability is challenged by increased model complexity.
It is therefore necessary to find a balance between the two.

\section{Current State of Phylogenetic Inference under Indel Models}
\label{sec:previous}

Realizing a coherent pipeline, in which alignment, phylogeny, and optionally ancestral sequences are inferred under the same evolutionary model, requires explicit treatment of indels, as they are the mechanistic link between alignment and phylogenetic trees.
This section therefore reviews how indels are modeled in existing approaches, from purely theoretical models to practical tools for analyzing multiple sequence datasets.
An overview of the software tools is given in \autoref{table::tools}.
Despite decades of effort, no existing method combines scalability, coherence and long indel modeling.

\subsection{Indel-Coding}
Among early attempts to incorporate the information of gap placement in MSAs into phylogenetic inference were so-called \enquote{indel coding} methods. 
These either treat gaps as an additional character in the substitution rate matrix or encode the gap patterns in the MSA in a separate data matrix that is used alongside the usual row-column representation of the alignment \cite{simmonsRelativePerformanceIndelcoding2007}.
Although computationally efficient, these methods lack biological realism, are potentially biased, and do not have desirable statistical properties due to their \adhoc nature \cite{redelingsInsertionsDeletionsComputational2024}.

\subsection{Parsimony}
The rapid growth of genomic data has increased the demand for scalable tools.
Despite having been superseded by statistically more rigorous and biologically more realistic models, parsimony-based methods have seen a comeback due to their computational speed.
ASR tools like GRASP \cite{foleyEngineeringIndelSubstitution2022} and Indelmip \cite{tuleOptimalPhylogeneticReconstruction2024a} infer an indel history under the parsimony criterion, where indel events can affect multiple characters.
Both use a partial order graph (POG) that represents the alignment and inferred ancestral indel events.
GRASP can find multiple paths through the POG with similar scores, enabling a crude estimation of ambiguity, but it is not guaranteed to find the global optimum.
Indelmip guarantees optimality but does not estimate ambiguity.
The way POGs are employed in both methods renders them incapable of modeling nested or overlapping indels.
Additionally, both methods permit characters to be reinserted, violating the assumption that characters in the same column are homologous.
IndelMaP \cite{iglhautPleaseMindGap2024} is a parsimony-based approach that treats insertions and deletions as separate evolutionary events.
With its affine gap penalties, the method can be applied to ASR, MSA, and tree inference. 
Moutet \textit{et al.} \cite{moutetAlgorithmsReconstructIndels2025} developed a parsimony framework for indel reconstruction that employs a more biologically realistic event-counting scheme than Indelmip.
Unlike heuristic approaches, such as GRASP, the method is guaranteed to recover an optimal solution under the specified parsimony criterion.
Furthermore, in contrast to IndelMaP, it allows a single event to affect multiple sites simultaneously.
Despite being restricted to deletion events, the framework incorporates a divide-and-conquer strategy that partially compensates for this limitation \cite{moutetAlgorithmsReconstructIndels2025}.
While these parsimony methods are scalable and, in the case of IndelMaP, tree-aware, they still lack a proper statistical model and therefore their accuracy decreases for more diverse sequences \cite{felsensteinInferringPhylogenies2004}.

\subsection{Tree-Aware Gaps in Score-Based Alignment}
Gaps are an essential part of alignments, but they do not always represent indel events, as, for instance, in traditional alignment approaches that lack tree-awareness.
One of the most popular score-based tools that addresses this issue is Prank \cite{loytynojaPhylogenyAwareGapPlacement2008}. 
It does so by accounting for the phylogenetic implications of the gap patterns created during progressive alignment along the guide tree.
In particular, gaps may be skipped and are thereby interpreted as insertion events.
Two alternative strategies are available for handling these inferred insertion events in subsequent alignment steps.
The default option allows additional characters to be aligned into the same column, effectively revising the previously inferred insertion event if sequences outside the current sub-alignment do not support it during subsequent alignment steps.
The \enquote{+F} option treats inferred insertions as permanent, preventing additional characters from being aligned to them in subsequent steps.
While this improves alignment accuracy if the guide tree is correct, it can lead to under-alignment when the guide tree is incorrect, since misidentified insertions become fixed and cannot be revised in subsequent alignment steps \cite{loytynojaPhylogenyAwareGapPlacement2008}.
Although its substitution scores are derived from evolutionary models, the method itself is not statistical, as the gap penalties are chosen in an \adhoc way.
Consequently, it lacks the advantages associated with fully statistical modeling approaches.

\subsection{Statistical Models}
The earliest mechanistic models that included indels were TKF91 \cite{thorneEvolutionaryModelMaximum1991} and its extension TKF92 \cite{thorneInchingRealityImproved1992}.
Exact closed-form solutions for the pairwise alignment likelihood have been found for both, but only at the cost of biologically unrealistic assumptions: TKF91 restricts indel events to single sites, while TKF92 introduces unobservable, unbreakable fragments of multiple characters.
Ideally, a model would allow overlapping indels and would also reflect empirically observed indel length distributions.
Empirical studies have shown that these distributions are often well described by a power law, although for some datasets a geometric distribution provides a better fit \cite{wygodaStatisticalFrameworkDetermine2024}.
This suggests that no single distribution adequately captures indel lengths across all datasets, reflecting non-random variation in indel patterns driven by distinct structural and functional constraints across genomic regions \cite{yangInsertionDeletionEvents2024, linEffectsShortIndels2017}.
Choosing a geometric indel length distribution and assuming that indels occur uniformly along the sequence yields the general geometric indel (GGI) model \cite{demaioCumulativeIndelModel2021}. 
Despite the computational convenience of the geometric distribution, no closed-form solution of the pairwise alignment likelihood has been found, as long indel events, the possibility of them overlapping, and variable sequence lengths give rise to highly complex evolutionary histories \cite{rivasEvolutionaryModelsInsertions2005, rivasProbabilisticPhylogeneticInference2008, rivasParameterizingSequenceAlignment2015}.
However, numerous attempts have been made to approximate this GGI model \cite{thorneInchingRealityImproved1992, miklosLongIndelModel2003, knudsenSequenceAlignmentsPair2003, rivasEvolutionaryModelsInsertions2005, redelingsIncorporatingIndelInformation2007, karinSimulationBasedApproachStatistical2018, holmesModelIndelEvolution2020, demaioCumulativeIndelModel2021}.

\subsubsection{Poisson Indel Process}
One approximation is the Poisson Indel Process (PIP) \cite{bouchard-coteEvolutionaryInferencePoisson2013}, which assumes that indels affect only a single site and that the insertion rate per site is inversely proportional to sequence length, thereby sacrificing locality.
Although both of these assumptions are biologically unrealistic, they allow for an exact closed-form solution of the likelihood of an MSA given the tree with a computational complexity linear in the number of sequences and their length. 
This model has been applied to alignment (ProPIP \cite{maioloProPIPToolProgressive2021}) and ASR (ARPIP \cite{jowkarARPIPAncestralSequence2023}).
Additionally, Pe\v{c}erska \textit{et al.} \cite{pecerskaJointAlignmentTree2021} proposed a frequentist, iterative approach to jointly infer tree and alignment under this model.

\subsubsection{Pair Hidden Markov Models}
Because the assumption of single-site indels leads to alignments with a tendency toward shorter and more fragmented gaps \cite{maioloProPIPToolProgressive2021}, alternative approaches have been developed to approximate the GGI model while accommodating long indel events.
These statistical models are usually described in a pairwise sequence context and later extended to multiple sequences.
Unlike the PIP model, these approaches do not sacrifice locality.
A convenient form for describing these models are pair hidden Markov models (pairHMMs) or their conceptual equivalent, transducers \cite{durbinBiologicalSequenceAnalysis1998, bradleyTransducersEmergingProbabilistic2007}.
The TKF models can also be described as pairHMMs \cite{lunterStatisticalAlignmentRecent2005}, but there has been substantial theoretical progress since then \cite{holmesModelIndelEvolution2020}.
However, Rivas and Eddy \cite{rivasParameterizingSequenceAlignment2015} have shown that no simple three-state pairHMM can represent the GGI model, as even if instantaneous indel lengths are geometrically distributed, the resulting gap length distributions after a finite evolutionary time are not.
Since an exact solution remains out of reach, approximations are unavoidable.
Although the TKF models are the only indel models for which a closed-form solution has been found, Holmes \cite{holmesModelIndelEvolution2020} showed that more recent models, such as the cumulative indel model \cite{demaioCumulativeIndelModel2021} and H20 \cite{holmesModelIndelEvolution2020}, approximate the GGI model considerably better than TKF or earlier approaches, like those published by Redelings and Suchard \cite{redelingsIncorporatingIndelInformation2007}, and by Miklos \textit{et al.} \cite{miklosLongIndelModel2003}.
However, practical tools have not yet caught up to these advances.
The GGI model, although mechanistically well motivated, remains a model and therefore an approximation of the true evolutionary process.
Indeed, recent work has shown that on the Pfam dataset the TKF92 model achieves a better fit than the more accurate approximations of the GGI model, although only marginally outperforming the H20 model \cite{largeNestedBirthdeathProcesses2026}.


\subsubsection{PairHMMs Applied to Trees}
While finding solutions to indel models is already challenging for pairwise sequences, extending these models to multiple sequences and phylogenetic trees adds an additional level of difficulty, not in terms of modeling, but in terms of computational complexity.
In the pairwise setting, the number of states in pairHMMs is constant, and inference via dynamic programming (e.g., Viterbi or forward-backward algorithm \cite{rabinerTutorialHiddenMarkov1989}) scales linearly with sequence length.
However, when this framework is extended to multiple sequences and trees (multipleHMM), the state space grows exponentially with the number of taxa \cite{holmesUsingGuideTrees2003}.
This makes inference computationally intractable.
However, different strategies exist to address this challenge.
One is to limit the growth of the state space by imposing restrictions on the set of admissible evolutionary histories.
Instead of considering all possible histories, a balance must be found between controlling state space complexity and retaining a sufficiently rich set of histories.
The state space restriction approach is implemented in ProtPal \cite{westessonAccurateReconstructionInsertionDeletion2012}, and in Historian \cite{holmesHistorianAccurateReconstruction2017}, which builds upon it for ASR and re-alignment.
Their strategy restricts the set of admissible paths through the full state graph, retaining only a subset of evolutionary histories that capture most of the probability mass.
This is achieved by incorporating sequence evidence directly into the construction of the multipleHMM.

Another strategy is to incorporate the indel history into the estimation, rather than marginalizing over all possible histories.
A particular realization of the indel history is then included directly in the probability calculation.
It can be encoded by wildcard sequences, which indicate the presence of ancestral characters.
Substitutions can still be marginalized under the common assumption that sites evolve independently.
With this encoding, the probability of the alignment and the indel history, given the tree, factorizes into a product of pairwise alignment probabilities, one per edge, and can therefore be computed in time linear in the number of taxa and sequence length \cite{redelingsIncorporatingIndelInformation2007}.
%
%
To the best of our knowledge, there is currently no frequentist method for joint inference under long-indel models, in particular none that co-estimates the indel histories.

\subsubsection{Consistency of Ancestral Co-Estimation in the Frequentist Framework}
Co-estimating indel histories raises the question of inference consistency.
One aspect of this question concerns the extraction of the historical signal from the alignment, which is a central component of both multi-step and joint frequentist inference.
However, unlike standard tree inference, where consistency holds under appropriate conditions \cite{truszkowskiMaximumLikelihoodPhylogenetic2016}, consistency as sequence length increases is not immediate when indel histories are co-estimated.
Longer alignments should provide a stronger historical signal, but they also require the estimation of a larger number of indel histories.
Even under a correctly specified model, it is unclear whether the estimator remains consistent for tree inference.
There is empirical evidence that co-estimation of ancestral sequences in tree inference is not consistent.
For example, TreeTime \cite{sagulenkoTreeTimeMaximumlikelihoodPhylodynamic2018}, which jointly estimates branch lengths and ancestral sequences in a gap-free setting, is statistically inconsistent \cite{shawJointMaximumLikelihood2019}.
A possible hope is that Dollo's constraint of at most a single insertion per column \cite{farrisPhylogeneticAnalysisDollos1977}, combined with restricting co-estimation to indel events rather than ancestral states, fixates less of the variability of the evolutionary process, and thereby moves the procedure closer in spirit to marginalization over latent histories.
Therefore, it is unclear how the estimator behaves when indel histories are co-estimated on tree topologies that are still being optimized and are therefore generally incorrect.


\subsubsection{Bayesian Co-Sampling}
In a Bayesian framework, co-estimation means co-sampling indel histories.
This can be done using Markov chain Monte Carlo (MCMC) to approximate the posterior distribution, as implemented in StatAlign \cite{novakStatAlignExtendableSoftware2008}, HandAlign \cite{westessonHandAlignBayesianMultiple2012}, and BAli-Phy \cite{redelingsBAliPhyVersion32021}, which jointly estimate the complete evolutionary history, including the tree, alignment, and indel events.
Alternatively, simulated annealing can be used to infer the maximum \aposteriori estimate, as in AliFritz \cite{fleissnerSimultaneousStatisticalMultiple2005}.


These examples show that Bayesian approaches can accommodate multiple-site indel processes and provide a coherent framework for the joint inference of all variables and parameters of interest.
They further permit the marginalization of nuisance quantities and provide full posterior uncertainty estimates.
This is an ideal setting in principle.
However, it remains largely limited to small datasets in practice.
For moderate to large-scale data, such methods face fundamental scalability constraints and become computationally intractable.
These methods typically require extensive MCMC sampling to explore the joint posterior distribution, leading to computational costs that scale poorly with dataset size \cite{fisherScalableBayesianPhylogenetics2022}.
Although there have been efforts to improve the efficiency \cite{zhangUsingParsimonyGuidedTree2020, fisherScalableBayesianPhylogenetics2022, truszkowskiOnlineTreeExpansion2023}, Bayesian methods still struggle to analyze large genomic datasets within reasonable time frames.
In contrast, frequentist approaches have the potential to scale more favorably, enabling the analysis of the large genomic datasets \cite{pecerskaJointAlignmentTree2021}.

\newpage

\begin{longtable}{lll >{\raggedright\arraybackslash}p{2.1cm} p{2cm} >{\raggedright\arraybackslash}p{2.4cm}}
	\label{table::tools} \\
	\caption{Tools with explicit indel treatment in tree, MSA, or ASR inference.}\\
	\hline
	\textbf{Tool} & \textbf{Reference} & \textbf{Year} & \textbf{Type} & \textbf{Framework} & \textbf{Indels} \\
	\hline
	\hline
	\endfirsthead
	\hline
	\textbf{Tool} & \textbf{Reference} & \textbf{Year} & \textbf{Type} & \textbf{Framework} & \textbf{Indels} \\
	\hline
	\hline
	\endhead
	Handel & \cite{holmesUsingGuideTrees2003} & 2003 & MSA & frequentist & TKF91 \\\hline
	IndelPeeling & \cite{lunterBayesianCoestimationPhylogeny2005} & 2005 & joint MSA and tree & Bayesian (MCMC) & TKF91 \\\hline
	PRANK & \cite{loytynojaAlgorithmProgressiveMultiple2005} & 2005 & MSA & score & phylogeny-aware scores \\\hline
	AliFritz & \cite{fleissnerSimultaneousStatisticalMultiple2005} & 2005 & joint MSA and tree & Bayesian (simulated annealing) & TKF92 \\\hline
	Indelign & \cite{kimIndelignProbabilisticFramework2007} & 2007 & Indel-history, (re-alignment) & frequentist & TKF92-like \\\hline
	DNAML in PHYLIP & \cite{rivasProbabilisticPhylogeneticInference2008} & 2008 & tree & frequentist & single site; gap as extra state; non-reversible \\\hline
	StatAlign & \cite{novakStatAlignExtendableSoftware2008} & 2008 & joint MSA and tree & Bayesian & TKF92-like \\\hline
	FSA & \cite{bradleyFastStatisticalAlignment2009} & 2009 & MSA & distance based & pairHMM to get distances \\\hline
	Ancestors & \cite{dialloAncestors10Web2010} & 2010 & ASR & frequentist & tree HMM \\\hline
	HandAlign & \cite{westessonHandAlignBayesianMultiple2012} & 2012 & joint MSA, tree and indel events & Bayesian & affine-gap transducer approximation \cite{miklosLongIndelModel2003} \\\hline
	FastML & \cite{ashkenazyFastMLWebServer2012} & 2012 & ASR & frequentist & indel coding (multiple sites) \\\hline
	POY5 & \cite{wheelerPOYVersion52015} & 2015 & joint MSA, tree and indel events & frequentist and parsimony & as extra character \\\hline

	e2msa & \cite{rivasParameterizingSequenceAlignment2015} & 2015 & MSA & frequentist & various pairHMMs \\\hline
	Historian & \cite{holmesHistorianAccurateReconstruction2017} & 2017 & ASR, (re-alignment) & frequentist & ProtPal \cite{westessonAccurateReconstructionInsertionDeletion2012} (with transducer approximation) \\\hline
	Bali-Phy 3 & \cite{redelingsBAliPhyVersion32021} & 2021 & joint MSA, tree and indel events & Bayesian (MCMC) & TKF92-like \\\hline
	ProPIP & \cite{maioloProPIPToolProgressive2021} & 2021 & MSA & frequentist & PIP \\\hline
	SpartaABC & \cite{loewenthalProbabilisticModelIndel2021} & 2021 & model parameters & Approximate Bayesian computation & long, overlapping indels \\\hline
	GRASP & \cite{foleyEngineeringIndelSubstitution2022} & 2022 & ASR & score & long-indel parsimony \\\hline
	ARPIP & \cite{jowkarARPIPAncestralSequence2023} & 2023 & ASR & frequentist & PIP \\\hline
	Indelmip & \cite{tuleOptimalPhylogeneticReconstruction2024a} & 2024 & ASR (indel events) & score & long-indel parsimony \\\hline
	IndelMaP & \cite{iglhautPleaseMindGap2024} & 2024 & MSA and ASR & score & phylogeny-aware parsimony \\\hline
	Deletion-only parsimony & \cite{moutetAlgorithmsReconstructIndels2025} & 2025 & ASR (indel events) & score & long-indel parsimony \\\hline
\end{longtable}

\section{Conclusion and Outlook} 


MSAs and phylogenies are fundamentally connected.
Together, they describe the evolutionary history of homologous sequences, suggesting that alignment and phylogeny inference should be treated as a unified inference problem rather than as separate tasks.
Because an alignment defines character homology, gaps should not be regarded as mere artifacts of the alignment process but as indel events that specify the homology paths of individual characters.
Explicitly modeling these events is therefore essential for a principled probabilistic treatment and the coherent application of evolutionary models throughout the inference pipeline.

\par
Indel models not only enable coherence but also provide a statistical framework for extracting the historical signal contained in indel events.
As indel-based markers become increasingly important for resolving challenging phylogenies and genomic dataset sizes increase, the demand for accurate and scalable inference methods will continue to grow.

\par
Bayesian methods provide a statistically rigorous framework for joint inference, including uncertainty estimates.
When computationally feasible, they should remain the method of choice.
However, their computational cost currently limits their application to relatively small datasets.
Consequently, large-scale analyses typically rely on multi-step pipelines composed of specialized tools, often employing different evolutionary models or, in the case of sequence alignment, heuristic methods without an explicit probabilistic model.
A promising compromise is offered by coherent inference pipelines, in which all stages are based on a common evolutionary model.
Although every model is necessarily an approximation and susceptible to misspecification, applying the same model across the pipeline reduces inconsistencies between inference stages, preserves the interpretability of the objective function, and provides a principled foundation for propagating uncertainty.

\par
The lack of scalable inference methods based on coherent indel-aware models implies that published phylogenies and alignments, particularly for deep divergences, may contain artifacts arising from inadequate treatment of indels.
Reanalysis under explicit indel models therefore provides an opportunity to reassess established results, while also promoting the broader adoption of uncertainty estimation in phylogenetic inference.
\par
By extracting historical signal from gaps, indel-aware methods may become susceptible to alignment errors that cause gap-rich regions.
Consequently, indel-aware inference requires a more careful consideration of MSA quality.
In contrast, methods that treat gaps as missing data effectively ignore this potentially misleading information and may therefore be less affected by such errors.
The trade-off is that they may not reveal those erroneous regions.

\par
Although deriving closed-form expressions for pairwise alignment likelihoods under realistic long-indel models is challenging, accurate approximations are available.
The remaining challenge is to translate these theoretical advances into scalable inference methods that provide coherent model usage and uncertainty propagation by design, making statistically principled inference the default rather than a responsibility placed on users assembling analysis pipelines.

\newpage

\backmatter

\section*{Declarations}

\subsection*{Competing Interests}
The authors have no conflicts of interest to declare that are relevant to the content of this
chapter.

\subsection*{Funding}
This work was supported by the Swiss National Science Foundation grant 315230\_215379 to M.A.






\bibliography{sn-bibliography}

\end{document}